\documentclass[aps,physrev,twocolumn,superscriptaddress,longbibliography]{revtex4-2}

\usepackage{amsmath,amssymb,amsfonts}
\usepackage{graphicx}
\usepackage{color}
\usepackage{comment}
\usepackage[colorinlistoftodos]{todonotes}

\usepackage{hyperref}
\hypersetup{colorlinks=true, citecolor=blue, linkcolor=blue, urlcolor=blue}

\begin{document}

\title{NetworkSINDy: Inferring the topology of complex power networks}

\author{Xinyi Wen}
\email{xinyi.wen@kit.edu}
\affiliation{Institute for Automation and Applied Informatics (IAI), Karlsruhe Institute of Technology, Hermann-von-Helmholtz-Platz 1, 76344 Eggenstein-Leopoldshafen, Germany}

\author{Leonardo Rydin Gorjão}
\email{leonardo.rydingorjao@ou.nl}
\affiliation{Department of Environmental Sciences, Faculty of Science, Open University of the Netherlands, The Netherlands}
\affiliation{Faculty of Science and Technology, Norwegian University of Life Sciences, 1432 Ås, Norway}

\author{Veit Hagenmeyer}
\email{veit.hagenmeyer@kit.edu}
\affiliation{Institute for Automation and Applied Informatics (IAI), Karlsruhe Institute of Technology, Hermann-von-Helmholtz-Platz 1, 76344 Eggenstein-Leopoldshafen, Germany}

\author{Benjamin Schäfer}
\email{benjamin.schaefer@kit.edu}
\affiliation{Helmholtz AI, Institute for Automation and Applied Informatics (IAI), Karlsruhe Institute of Technology, Hermann-von-Helmholtz-Platz 1, 76344 Eggenstein-Leopoldshafen, Germany}

\date{\today}

\begin{abstract}


Recovering network topology and interaction strengths from observed dynamics is a central problem in the study of complex systems.
In power grids, the switching and outage of lines alter the network structure, therefore, reliable topology inference based on dynamic measurement data is required.
In the present work, we present NetworkSINDy, a node-local implementation of Sparse Identification of Nonlinear Dynamics (SINDy) to recover the coupling topology and interaction strengths of networks governed by swing-equation dynamics.
By leveraging sparse regression with physical constraints, we simultaneously infer network topology and edge weights. 
The inferred coefficients correspond directly to physical grid parameters.
Furthermore, simulations using the learned coupling matrix successfully reproduce the system's angular velocity dynamics.
Additionally, this work provides a benchmark and demonstrates the framework's foundational potential for the reconstruction of dynamical network structure.
\end{abstract}


\maketitle

\section{Introduction}
Many complex systems, including critical engineered infrastructures, are characterized by interaction topologies. 
However, the related network structure is often not directly accessible and needs to be inferred from observed system dynamics.
Inferring the interaction structure of a dynamical system from observed time series is therefore a central problem in nonlinear science~\cite{timme2007revealing,strogatz2001exploring, gao2022autonomous}.
Given measurements of a system's trajectories, such as phase angles, the objective is to determine which components interact and how strongly, thereby recovering the underlying network topology that governs the dynamics.
In power systems, the network topology and its coupling strengths govern stability margins, fault propagation, and the controllability of the grid~\cite{newman2018networks, liu2011controllability}.
Accurate inference of a power grid's structure from dynamic measurements can be crucial for explanatory modeling, system control, and for remotely identifying faults or failures in power networks~\cite{anderson2021power}.

One of the problems that can be addressed through network inference is the detection of changes in network topology, for instance, following the switching, tripping, or failure of power transmission lines. Fault localization is one such problem; it becomes particularly challenging when information regarding the actual coupling within the power grid is limited~\cite{kundur2022power}.
Transmission System Operators (TSOs) or Distribution System Operators (DSOs) typically possess information regarding the nominal connection configuration of their power grids. If the topology inferred from dynamic measurement data deviates from this nominal network model, such a discrepancy can indicate faults, localized measurement errors, or potential security threats.
Due to the nature of rapid power flow under faults or changes in a power system, dynamic variables in a power grid, such as rotor angle and frequency, vary strongly within time periods of up to 20 seconds~\cite{anderson2021power}.
TSOs and DSOs therefore monitor frequency and phase angles carefully throughout their grids to ensure not only stability but also robustness. 
Despite the availability of such high-resolution measurements, deriving the underlying network topology and the exact coupling strengths remains a fundamental and nontrivial challenge.
A key difficulty arises from the combination of high dimensionality and structural sparsity: the number of possible edges grows quadratically with the number of buses, while only a small fraction are physically realized.
Here, we focus on recovering the coupling matrix from complete phase-angle and frequency observations, treating power injections, inertia, and damping as known, a full-observability setting also adopted in learning transmission dynamics from phasor measurement unit (PMU) data~\cite{lokhov2018online}.

Several data-driven approaches have been proposed to infer network topology from dynamical measurements. 
Correlation and mutual information-based methods can detect pairwise interactions but typically require stationarity and do not exploit structural sparsity~\cite{weng2016distributed, speckhard2025grid, bolognani2013identification, liu2023partial}.
Compressed-sensing and $\ell_1$-regularized approaches have been applied to linear dynamical systems and have demonstrated recovery guarantees under incoherence conditions in general signal processing theory~\cite{huang2019reweighted} as well as in power-system-specific applications~\cite {basiri2018inferring}.
Steady-state approaches based on the inverse power-flow formulation recover the admittance matrix from nodal power and voltage measurements~
\cite{yuan2022inverse, deka2017structure}.
Schmidt et al.~\cite{schmidt2022inferring} reconstruct network
interactions in the presence of hidden dynamical variables,
including a frequency-only formulation for swing-equation networks.
Differences in available observations and estimation procedures
motivate comparisons using common trajectories and evaluation rules.


To exploit sparsity in network inference from transient data,
we use Sparse Identification of Nonlinear Dynamics
(SINDy)~\cite{brunton_discovering_2016}. SINDy represents dynamical
equations as sparse combinations of candidate functions.
In our implementation, nonnegative Elastic Net combines
$\ell_1$ and $\ell_2$ penalties to identify an initial support for the coupling coefficients~\cite{zou2005regularization}.
Sparse identification has also been applied to biological networks~\cite{mangan_inferring_2016}, and more recently,
pairwise and higher-order interactions in oscillator networks~\cite{delabays2025hypergraph}. In power systems, it has been applied to parameter estimation and model identification~\cite{hamid2022power, saric2020symbolic}.

Sparse regression is particularly effective for systems with known interaction function, but for which the topology is unknown~\cite{mangan_inferring_2016}: the library can be constructed directly from the known functional form, reducing the regression to a topology-identification problem.
To apply sparse regression in power systems, we require a model for the power grid dynamics.
We will do so by using the swing equation, which describes the acceleration of a rotor/generator with a given inertia and damping exchanging power with other rotors/generators.
Neglecting ohmic losses, the power exchanged between two connected nodes depends solely on the sine of the difference between their rotor angles. The resulting dynamics constitute a second-order Kuramoto model, i.e., a network of inertial phase oscillators with sinusoidal coupling~\cite{filatrella2008analysis}.

Here, we present NetworkSINDy, a nodewise sparse-regression formulation that uses the sinusoidal interaction law of the swing equation to infer network topology and effective coupling strengths. The fitted coefficients correspond directly to candidate interactions between nodes.

This article is structured as follows.
In Section~\ref{sec:method}, we introduce the swing-equation model, NetworkSINDy with nonnegative Elastic Net initialization and
subsequent coefficient refinement, and the comparison methods.
Section~\ref{sec:experimental_design} describes the network
benchmarks, trajectory generation, and evaluation metrics.
Section~\ref{sec:results} reports topology and weight recovery,
the effects of perturbation amplitude and observation noise,
and the accuracy and runtime comparisons. 
We close with a discussion and outlook in Sec.~\ref{sec:discussion}.

\section{Sparse Regression-Based Network Inference}\label{sec:method}
The methodological foundation of this study lies in the Sparse Identification of Nonlinear Dynamics (SINDy) framework~\cite{brunton_discovering_2016}.
The core principle of SINDy is that the governing equations of a dynamical system can be approximated as a linear combination of a few basis functions (e.g., polynomials, trigonometric terms).
Formally, this is expressed as
\begin{align}
\dot{\mathbf{x}}(t) = \mathbf{f}(\mathbf{x}(t)) \approx \boldsymbol{\Theta}(\mathbf{x}(t)) \boldsymbol{\Xi},
\label{eq:eq1}
\end{align}
where $\mathbf{x}(t)\in\mathbb{R}^{1\times d}$ is the row
state vector and $\dot{\mathbf{x}}(t)$ is its time derivative. The row vector $\boldsymbol{\Theta}(\mathbf{x}(t))\in\mathbb{R}^{1\times p}$
contains the values of $p$ candidate functions at time $t$. The matrix $\boldsymbol{\Xi}\in\mathbb{R}^{p\times d}$ contains the sparse coefficients.

\begin{figure*}[t]
{\centering
\includegraphics[width=2\columnwidth]{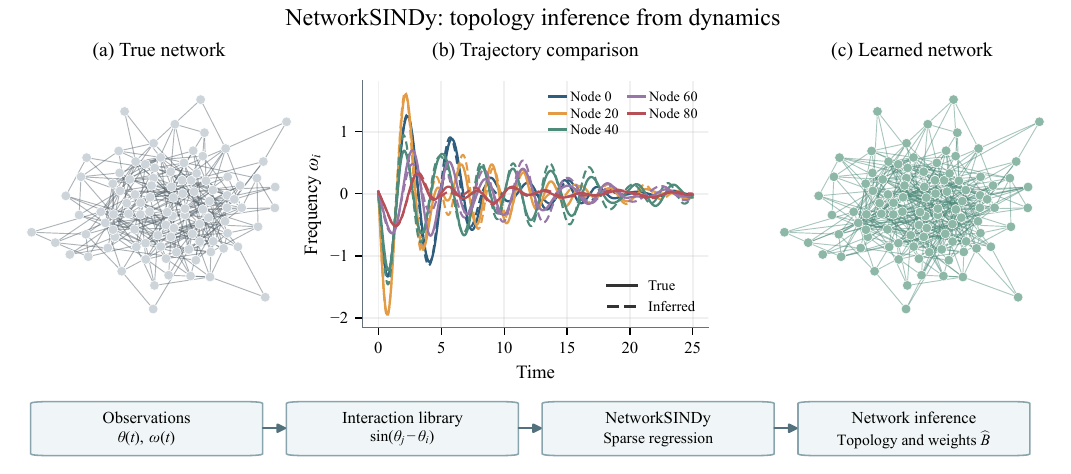}
\par}
\caption{
Overview of NetworkSINDy on a 100-node ER network with homogeneous coupling $0.6$, using noise-free observations.
(a) Ground-truth network. 
(b) Frequency trajectories for nodes 0, 20, 40, 60, and 80, generated using the true couplings (solid lines) and learned couplings (dashed lines). 
(c) Network topology inferred using NetworkSINDy.
}
\label{fig:workflow}
\end{figure*}

Evaluating these functions at $N$ sample times gives the
library matrix
$\boldsymbol{\Theta}(\mathbf{X})\in\mathbb{R}^{N\times p}$,
where $\mathbf{X}\in\mathbb{R}^{N\times d}$ contains one
observed state per row.
Thus, the problem of identifying the system dynamics $\mathbf{f}(\mathbf{x}(t))$ is transformed into a sparse regression problem. 
In the context of network inference, these functions relate to the underlying interactions between nodes. We formulate NetworkSINDy for the swing-equation model and then introduce the OLS and Schmidt methods
used for comparison. 
Figure~\ref{fig:workflow} illustrates the workflow of NetworkSINDy.

\subsection{NetworkSINDy for Power-Network Inference}
We propose the NetworkSINDy framework for the nodewise sparse-regression formulation that infers network connections and coupling strengths from a library of candidate interactions. The laws of interaction dictate the model library, while physical assumptions establish constraints on the coefficients. In the following, we apply this framework to a network of coupled oscillators with nonnegative and symmetric couplings.

We use the second-order swing equation to describe power grid dynamics~\cite{filatrella2008analysis,machowski2020power, witthaut_collective_2022}. 
For each node \( i \in \{1,\dots,n\} \) in a power network, we use the swing-equation model \begin{align}
 \dot\theta_i &= \omega_i,\\
 M_i\dot\omega_i+D_i\omega_i-P_i
 &=\sum_{j=1}^{n}B_{ij}\sin(\theta_j-\theta_i),
 \label{eq:swing}
\end{align}
where $\theta_i$ and $\omega_i$ are the phase angle and angular frequency at node $i$.
The inertia $M_i$, damping coefficient $D_i$, and constant power injection $P_i$ at node $i$ are known.
Positive $P_i$ denotes net power generation, while negative $P_i$ denotes net power consumption by loads.
For the balanced network considered here, total generation equals total consumption, so $\sum_i P_i=0$.
In all experiments, we use $M_i=1$ and $D_i=0.2$. 

The entry $B_{ij}$ is the effective electrical coupling
between nodes $i$ and $j$. 
The unknown coupling matrix $\mathbf{B}\in\mathbb{R}^{n\times n}$ is symmetric and nonnegative, with a zero diagonal, and the underlying interaction graph is sparse.

The swing-equation model assumes constant voltage magnitudes across the network and thus represents only phase-angle and frequency dynamics.
Assuming negligible ohmic losses, the coupling strength is proportional to the imaginary part of the elements of the nodal admittance matrix and is weighted by the voltage magnitudes~\cite{witthaut_collective_2022}.

At sample time $t_k$, with $k=1,\ldots,N_i$, the candidate interactions and regression targets for node
$i\in\{1,\ldots,n\}$ are 
\begin{align}
 (\boldsymbol{\Phi}_i)_{kj}
 &=\sin\!\left(\theta_j(t_k)-\theta_i(t_k)\right),
 \quad j\ne i,\\
 (\mathbf{y}_i)_k
 &=M_i\dot{\omega}_i(t_k)+D_i\omega_i(t_k)-P_i,
 \label{eq:target}
\end{align}
where $N_i$ is the number of retained time samples for node
$i$, and $j$ runs over all nodes except $i$.
The columns of $\boldsymbol{\Phi}_i$ are labeled by these node indices in increasing node order.
Thus,
$\boldsymbol{\Phi}_i\in\mathbb{R}^{N_i\times(n-1)}$
and $\mathbf{y}_i\in\mathbb{R}^{N_i}$.

The local coupling vector is
\[
 \mathbf{b}_i=
 [B_{i1},\ldots,B_{i,i-1},B_{i,i+1},\ldots,B_{in}]^{\mathsf T}
 \in\mathbb{R}^{n-1},
\]
and the inference problem is written as
$\mathbf{y}_i\approx\boldsymbol{\Phi}_i\mathbf{b}_i$.

For node $i$, the SINDy coefficient vector, with the self-coupling fixed at zero, is 
\begin{equation}
 \boldsymbol{\xi}_i=
 [B_{i1},\ldots,B_{i,i-1},0,B_{i,i+1},\ldots,B_{in}]^{\mathsf T}.
 \label{eq:node_coefficients}
\end{equation}
This fixed zero entry is not included in the local vector $\mathbf{b}_i$. Stacking the node vectors yields the global coefficient matrix
\begin{equation}
 \boldsymbol{\Xi}=
 [\boldsymbol{\xi}_1,\ldots,\boldsymbol{\xi}_n]
=\mathbf{B}^{\mathsf T}\in\mathbb{R}^{n\times n},
 \label{eq:global_coefficients}
\end{equation}
Under the symmetry assumption
$\mathbf{B}=\mathbf{B}^{\mathsf T}$, we also have
$\boldsymbol{\Xi}=\mathbf{B}$.
This matrix represents both the network topology and the coupling strengths.
The assumptions used here, along with potential extensions, are as follows.
\begin{enumerate}
 \renewcommand{\labelenumi}{(\roman{enumi})}
 \item \emph{Nonnegative couplings.} For $i\ne j$, we assume $B_{ij}\geq0$.
Nonnegativity is enforced during both the initial sparse initialization and the subsequent refinement of coefficients. 

\item \emph{Symmetric couplings.} 
For the lossless, reciprocal connections considered here, the condition $B_{ij}=B_{ji}$ holds. Consequently, $\boldsymbol{\Xi}=\mathbf{B}$, and the number of independent edge weights to be estimated is $n(n-1)/2$. The nodal equations are fitted independently, with no joint symmetry constraint imposed during the optimization process. Let $\widetilde B_{ij}$ denote the coupling estimate obtained
from the regression for node $i$. Symmetry is enforced after optimization is complete by setting $\widehat B_{ij}=(\widetilde B_{ij}+\widetilde B_{ji})/2$. If the directed estimation results are retained, this approach can be extended to scenarios involving directed interactions.

\item \emph{Known connections or weights.}
Partial network information can be incorporated into the model by fixing specific coefficients and subtracting their known contributions from the regression target. This encompasses various scenarios, for instance, knowing that a connection is absent (i.e., $B_{12}=0$), or knowing the value of a specific weight (e.g., $B_{23}=1$). In our experiment, such off-diagonal information is not utilized; all candidate connections and weights are treated as unknowns, with the sole exception of setting $B_{ii}=0$ to exclude self-coupling. The NetworkSINDy framework can accommodate partial line information through user-specified fixed coefficients.
\end{enumerate}


An initial support is obtained by first normalizing the library columns and then applying nonnegative Elastic Net~\cite{zou2005regularization}.
We normalize each column of $\boldsymbol{\Phi}_i$ by its
Euclidean norm, and denote the resulting library by
$\widetilde{\boldsymbol{\Phi}}_i$.
The initial coefficients are obtained by solving
\begin{equation}
 \begin{aligned}
 \min_{\mathbf{c}_i\geq\mathbf{0}}\quad&
 \frac{\|\mathbf{y}_i-
 \widetilde{\boldsymbol{\Phi}}_i\mathbf{c}_i\|_2^2}{2N_i}
 \\
 &+\alpha_{\mathrm{EN}}\left(
 \rho\|\mathbf{c}_i\|_1+
 \frac{1-\rho}{2}\|\mathbf{c}_i\|_2^2\right).
 \end{aligned}
 \label{eq:elastic_net}
\end{equation}
In this formula, $N_i$ is the number of retained samples, and $\mathbf{c}_i\in\mathbb{R}^{n-1}$ denotes the coefficient expressed on the normalized scale.
We use $\alpha_{\mathrm{EN}}=10^{-6}$ and $\rho=0.95$. The parameter $\alpha_{\mathrm{EN}}$ controls the overall
penalty strength, while $\rho=0.95$ places greater weight on the sparsity penalty and retains a quadratic penalty.
Elastic Net selects the initial support, which is subsequently refined by ridge fitting and pruning.
After dividing by the column norms, iterative ridge fitting prunes coefficients at or below the internal support threshold of $0.05$, which is well below the synthetic edge weights. The retained coupling terms are then refined by nonnegative least squares. The resulting directed estimates constitute $\widetilde {\mathbf{B}}$, which is then symmetrized in the manner described previously.

\subsection{Perturbations, Observations, and Topology Decisions}
\label{subsec:observation}
We study network reconstruction from transient responses generated by perturbing a reference state, where the perturbation amplitude and observation noise determine the information available for inference. To evaluate topology recovery, we convert the fitted couplings into predicted edges using a decision threshold.
For synthetic networks and SimBench grid models, initial frequency perturbations are independent, uniform offsets from a reference state:
$\omega_i(0)=\omega_i^{\mathrm{ref}}+u_i$,
where $u_i\sim\mathcal{U}[-\delta_\omega,\delta_\omega]$.
Synthetic trajectories also include initial phase-angle offsets.
Their reference states are balanced equilibria.
For SimBench, the reference state is the final recorded state of an unperturbed warm-up simulation over 60 model time units, starting from the power-flow phase angles and zero frequency deviations.
The observation model is
\begin{equation}
 \begin{aligned}
  \theta_i^{\mathrm{obs}}(t_k)&=\theta_i(t_k)+\eta^\theta_{ik},\\
  \omega_i^{\mathrm{obs}}(t_k)&=\omega_i(t_k)+\eta^\omega_{ik},
 \end{aligned}
 \label{eq:observations}
\end{equation}
with independent $\eta^\theta_{ik},\eta^\omega_{ik}\sim\mathcal{N}(0,\epsilon^2)$. 
Noise is added to observations after simulation. 
For phase angles, $\epsilon=0.001$, $0.005$, $0.01$, $0.05$,
and $0.1$~rad correspond to standard deviations of approximately
$0.06^\circ$, $0.29^\circ$, $0.57^\circ$, $2.9^\circ$,
and $5.7^\circ$, respectively.
For reference, the steady-state accuracy requirement for PMUs limits the total vector error to 1\%, which bounds a pure phase error at about $0.01$~rad~\cite{lombardi2021timing}.
To evaluate the topological structure, an unordered pair $(i, j)$ is identified as an edge if $|\widehat B_{ij}| > \tau$. 

\subsection{Comparison Methods: OLS and Schmidt}
\label{comparisons}
We compare topology and coupling-weight recovery under different regression constraints and observation requirements.
For each trial, all three methods use the same frequency derivatives and retained time samples.

The full-state ordinary least squares (OLS) baseline method solves the unregularized problem: 
\begin{equation}
\widetilde{\mathbf{b}}_i^{\mathrm{OLS}}
=\arg\min_{\mathbf{b}_i}
\|\boldsymbol{\Phi}_i\mathbf{b}_i-\mathbf{y}_i\|_2^2.
 \label{eq:direct_ls}
\end{equation}
The fitted vector $\widetilde {\mathbf{b}}_i^{\mathrm{OLS}}$ supplies the
off-diagonal entries of row $i$ in $\widetilde {\mathbf{B}}^{\mathrm{OLS}}$.
In this fitting process, no sparsity penalties, sign constraints, or upper bounds on the coefficients are imposed. Similar to the NetworkSINDy approach, a symmetric matrix can be obtained by averaging the directed estimates. Both methods rely on observed phase angles and frequencies.

The method proposed by Schmidt et al. \cite{schmidt2022inferring} reconstructs coupling relationships using only frequency information, requiring neither observed phase angles nor their initial values. By integrating the frequencies to obtain $\psi_i(t)=\int_0^t\omega_i(s)\,\mathrm ds$, the following expression is fitted via least squares:
\begin{equation}
\begin{aligned}
(\mathbf{y}_i)_k\approx\sum_{j=1}^n\bigl[
&a_{ij}\sin(\psi_j(t_k)-\psi_i(t_k))\\
&+c_{ij}\cos(\psi_j(t_k)-\psi_i(t_k))\bigr]
\end{aligned}
\label{eq:schmidt_library}
\end{equation}
where the coefficients of the sine and cosine terms incorporate information regarding the unknown initial phase differences. The undirected coupling amplitude is defined as
\begin{equation}
\widehat B_{ij}^{\mathrm{Schmidt}}=
\frac{1}{2}\sqrt{(a_{ij}+a_{ji})^2+(c_{ij}-c_{ji})^2},
\quad i\ne j, \label{eq:schmidt_amplitude}
\end{equation}
where the diagonal elements are zero; this definition follows Equation (20) in \cite{schmidt2022inferring}. The function library retains all $2n$ sine and cosine terms, including the constant terms. Before selecting the samples for fitting, the frequencies are integrated over the entire recorded interval.

\section{Experimental Design}
\label{sec:experimental_design}
Topology and weight recovery are evaluated on synthetic networks and on SimBench high-voltage benchmarks.
SimBench provides benchmark electrical grid models for
power-system studies~\cite{meinecke2020simbench}.
The synthetic experiments offer controlled random and spatial network configurations. SimBench is then used to test whether accurate recovery extends to benchmark grid topologies and how it responds to initial
perturbations and measurement noise under simulated swing-equation
dynamics.
Each reconstruction uses a single multivariate trajectory
containing simultaneous observations of all nodes.
Reported statistics summarize reconstruction scores across
independently fitted trials.
Subsequent sections will detail the network construction process, the trajectory and observation schemes, and the specific evaluation metrics used for edge detection and the estimation of coupling weights.

\subsection{Synthetic Network Benchmarks}
\label{subsec:synthetic_design}

We evaluate two synthetic network and coupling configurations: connected Erd\H{o}s--R\'enyi (ER) graphs~\cite{erd6s1959random,gilbert1959random} with homogeneous coupling and Schultz model spatial growth networks~\cite{schultz2014random} with heterogeneous coupling.
For each configuration, we consider $n\in\{20,40,\ldots,200\}$, with 20 independent trials per size and configuration.
Each trial generates a graph, coupling weights, equilibrium state, and initial perturbations.

For the ER configuration, the edge probability is 
\begin{equation}
 p_{\mathrm{ER}}(n)=\max\left\{
 \frac{4}{n-1},\frac{1.5\ln n}{n}\right\},
\end{equation}
and disconnected graphs are rejected. All existing edges have the fixed
weight $B_{ij}=0.6$, while non-edges have zero weight.

For the Schultz configuration, additional edges from new nodes and between existing nodes are attempted with probability $0.1$ each. Initial redundant-edge selection uses Euclidean distance and a graph-distance exponent of $0.5$.
Existing edges receive log-normal weights with mean $0.6$ and coefficient of variation $0.5$, introducing positive, right-skewed heterogeneity while matching the expected ER weight (median $\approx0.537$; central 95\% interval $\approx[0.213,1.355]$).
All coupling matrices are symmetric with zero diagonal elements.

\subsection{SimBench High-Voltage Cases}
\label{subsec:hv_design}
\begin{figure}[t]
 \centering
 \includegraphics[width=\columnwidth]{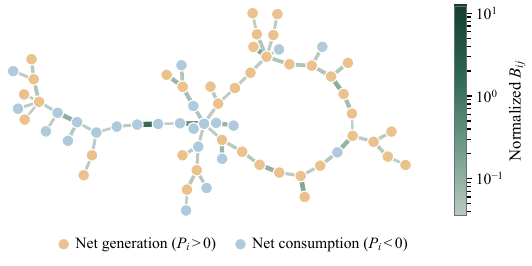}
 \caption{Ground-truth topology of the SimBench M0 case, with 64 nodes and 64 undirected edges. Node colors distinguish net generation ($P_i>0$) and
net consumption ($P_i<0$).}
 \label{fig:simbench_topology}
\end{figure}

We use six high-voltage cases from SimBench~\cite{meinecke2020simbench}, comprising the mixed and urban network types under scenarios $0$, $1$, and $2$.
We denote these cases M0--M2 and U0--U2, respectively (M0 in Fig.~\ref{fig:simbench_topology}).

We obtain an AC power-flow solution using pandapower~\cite{thurner2018pandapower}.
It provides voltage magnitudes and equilibrium angles. For $i\ne j$, the unnormalized effective coupling is
\begin{equation}
 B^{\mathrm{raw}}_{ij}=|V_i||V_j|
\operatorname{Im}\!\left[(Y_{\mathrm{bus}})_{ij}\right],
\end{equation}
where $V_i$ is the complex voltage at bus $i$, whose magnitude $|V_i|$
comes from the power-flow solution, and $Y_{\mathrm{bus}}$ is the
complex nodal admittance matrix, with $(Y_{\mathrm{bus}})_{ij}$ the
mutual admittance between buses $i$ and $j$.
We set $B^{\mathrm{raw}}_{ii}=0$ to exclude self-coupling.
Consistent power injections are constructed from the equilibrium angles. Both the coupling matrix and injections are divided by the mean absolute
true-edge coupling, yielding a mean normalized true-edge weight of one.

\subsection{Trajectories, Observations, and Replication}
The synthetic trajectories use initial angle offsets and frequency offsets drawn from uniform distributions over the intervals $[-1, 1]$ and $[-0.05, 0.05]$, respectively. We collect $20n$ noise-free samples over a duration of $n/4$ time units. The SimBench trajectories incorporate only initial frequency perturbations, with 4,000 samples collected over 50 time units. The SimBench values are \begin{align}
 \delta_\omega&\in\{0.01,0.05,0.1,0.5,1\},\\
 \epsilon&\in\{0,0.001,0.005,0.01,0.05,0.1\}.
\end{align}
Noise is added according to Eq.~\ref{eq:observations}. 
The synthetic size-scaling benchmark uses exact model derivatives.
In the SimBench experiments, all three methods use Savitzky--Golay (SG) differentiation~\cite{savitzky1964smoothing}.
An additional noise experiment at $n=100$ uses these 20 trajectories per configuration with the same $\epsilon$ levels, and all methods use calibrated SG derivatives, including at $\epsilon=0$.
Each condition uses 20 evaluation realizations. 
SG estimates frequency derivatives through local polynomial fits to limit noise amplification during differentiation.
For each noise level, we select the window length and polynomial degree by minimizing the mean relative derivative mean-squared error on independent calibration trajectories.
A local sensitivity check at $n=100$ used three trajectories per synthetic configuration, testing
$\alpha_{\mathrm{EN}}\in\{10^{-7},10^{-6},10^{-5}\}$ and $\rho\in\{0.90,0.95,0.99\}$.
We considered noise-free observations with exact derivatives and $\epsilon=0.005$ with calibrated SG derivatives, keeping all other settings unchanged.
Changes in mean F1 relative to $\alpha_{\mathrm{EN}}=10^{-6}$ and $\rho=0.95$ ranged from $-0.133$ to $+0.027$; no setting increased the noise-free mean F1 by more than $0.001$.

\subsection{Metrics and Statistical Analysis}
\label{subsec: metrics}
The topological decision rule converts the fitted weights into a predicted set of edges: a connection exists between a pair of nodes $i < j$ if $|\widehat B_{ij}| > \tau$. In comparisons based on a fixed threshold, all methods employ a pre-specified threshold $\tau$ ($\tau = 0.001$ for synthetic datasets, and $\tau = 0.05$ for SimBench datasets).

Let $TP$, $FP$, $TN$, and $FN$ denote the true-positive, false-positive,
true-negative, and false-negative edge counts. We report
\begin{align}
 \mathrm{Specificity}&=\frac{TN}{TN+FP}, &
 \mathrm{Recall}&=\frac{TP}{TP+FN},\\
 \mathrm{Precision}&=\frac{TP}{TP+FP}, &
 F1&=\frac{2TP}{2TP+FP+FN}.
\end{align}
Specificity is interpreted alongside precision and F1 because non-edges
greatly outnumber edges in sparse networks.

The Frobenius norm $\lVert B\rVert_F=(\sum_{i,j}B_{ij}^2)^{1/2}$
measures matrix magnitude~\cite{golub2013matrix}. To measure relative
weight error, let $\mathcal E$ denote the set of true edges, where each edge is counted only once with $i<j$, and define
\begin{equation}
 E_{\mathrm{edge}}=
 \left[
 \frac{\sum_{(i,j)\in\mathcal E}(\widehat B_{ij}-B_{ij})^2}
 {\sum_{(i,j)\in\mathcal E}B_{ij}^2}
 \right]^{1/2}.
 \label{eq:edge_error}
\end{equation}
The corresponding error for the entire matrix is given by 
$E_{\mathrm{all}}=\lVert\widehat B-B\rVert_F/\lVert B\rVert_F$.
Both quantities are computed from unthresholded coefficients.
$E_{\mathrm{edge}}$ accounts for missed true edges, whereas
$E_{\mathrm{all}}$ additionally incorporates spurious couplings that appear at positions corresponding to non-edges (i.e., connections that should not exist).

Average Precision (AP) summarizes the precision--recall
ranking obtained from the absolute fitted coefficients. 
To analyze the effect of thresholding in the size-scaling
benchmark, we apply the same Otsu histogram-based rule~\cite{otsu1979threshold} across all methods. This process includes coefficients that are exactly zero. This rule determines a threshold based on the fitted distribution of weights and does not rely on ground-truth edge labels. Notably, both AP and weight error are independent of the topological threshold.


For each SimBench true edge and condition, we apply a two-sided Wilcoxon
signed-rank test~\cite{wilcoxon1992individual} using the signed coefficient errors obtained from  $20$ evaluation seeds. The null hypothesis for this test is that the error distribution is symmetric about zero. Under each condition, we apply the Holm correction~\cite{holm1979simple} to account for multiple edge-wise tests, with the significance level set at $\alpha=0.1$. These tests are intended to diagnose signed errors; a failure to reject the null hypothesis does not imply that the weights have been accurately recovered.



\begin{table*}[t]
 \centering
 \small
 \setlength{\tabcolsep}{3pt}
 \caption{Synthetic means over 200 paired trials per configuration: ten sizes and 20 seeds per size. Topology metrics use threshold $0.001$, except the final F1 column, which uses the shared Otsu rule. AP and weight errors use unthresholded estimates.}
 \label{tab:synthetic_summary}
 \begin{tabular}{llrrrrrrrr}
  \hline
  Configuration & Method & Spec. & Recall & Prec. & F1 & AP & $E_{\mathrm{edge}}$ & $E_{\mathrm{all}}$ & \shortstack{F1\\(Otsu)} \\
  \hline
  ER, homogeneous & NetworkSINDy & 0.976 & 0.998 & 0.817 & 0.897 & 0.996 & 0.136 & 0.170 & 0.989 \\
   & OLS & \textbf{1.000} & \textbf{1.000} & \textbf{1.000}& \textbf{1.000} & \textbf{1.000} & $\textbf{0.000}$ & \textbf{0.000} & \textbf{1.000} \\
   & Schmidt & 0.006 & \textbf{1.000} & 0.088 & 0.156 & 0.980 & 0.161 & 0.327 & 0.973 \\
  \hline
  Schultz, heterogeneous & NetworkSINDy & \textbf{0.993} & 0.999 & \textbf{0.875} & \textbf{0.931} & 0.995 & 0.077 & 0.099 & 0.892 \\
   & OLS & 0.819 & \textbf{1.000} & 0.563 & 0.588 & \textbf{1.000} & \textbf{0.023} & \textbf{0.040} & \textbf{0.904} \\
   & Schmidt & 0.015 & \textbf{1.000 }& 0.035 & 0.065 & 0.846 & 0.316 & 3.166 & 0.676 \\
  \hline
 \end{tabular}
\end{table*}
\section{RESULTS}\label{sec:results}
We first examine topology and weight recovery on the synthetic networks, then assess the impact of initial frequency perturbations and observation noise across six SimBench test cases. Finally, we report the comparisons with other methods, and runtime.

\subsection{Synthetic Topology and Weight Recovery}

For NetworkSINDy, the recall is close to 1 in both configurations, whereas precision is lower. As a result, although most true edges are detected, some extra inferred edges persist. This difference is reflected in the F1 scores, which average 0.897 for ER with homogeneous weights and 0.931 for Schultz networks with heterogeneous weights (Table~\ref{tab:synthetic_summary}).

\begin{figure*}
   \centering
\includegraphics[width=2\columnwidth]{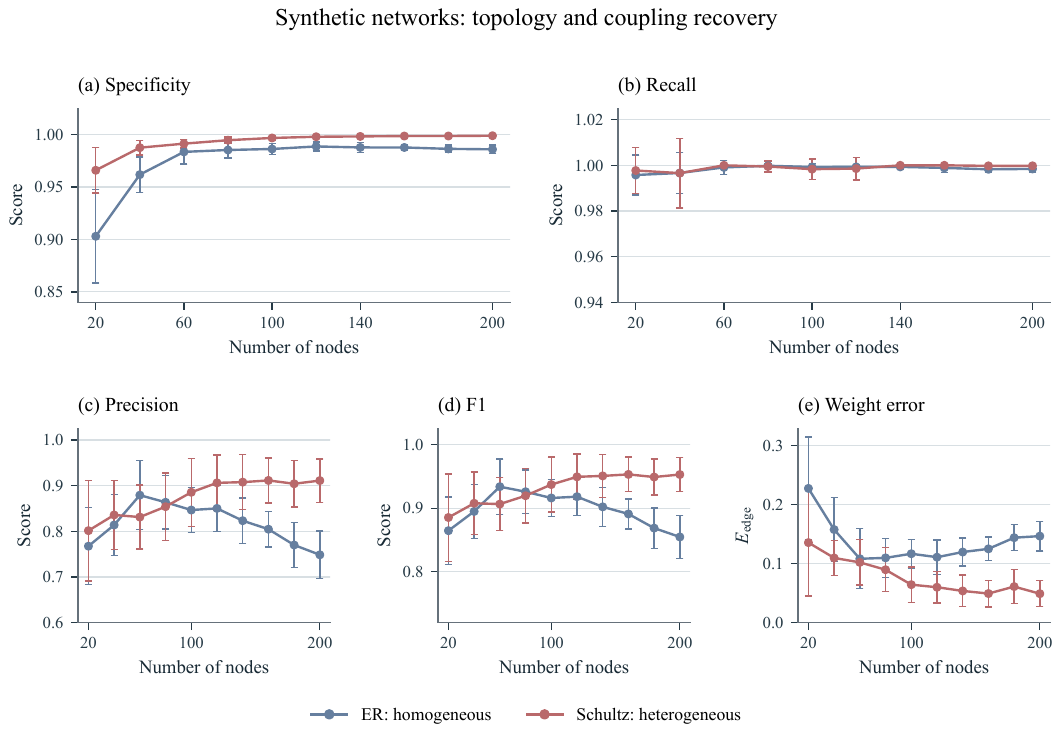}
\caption{\label{fig:synthetic_recovery} 
NetworkSINDy recovery on synthetic networks: (a) specificity,
 (b) recall, (c) precision, (d) F1, and (e) true-edge relative weight
 error. Points and error bars denote means and sample standard
 deviations over 20 trials per size. Topology uses threshold $0.001$;
 weight error uses unthresholded estimates. 
}
 
\end{figure*}

Figure~\ref{fig:synthetic_recovery} illustrates how recovery performance varies with network size. For ER networks, the mean F1 is 0.865 at $n=20$, rises to 0.916 at $n=100$, and then drops to 0.855 at $n=200$; performance therefore does not improve monotonically with size. For Schultz networks, the F1 shows an increasing trend. 
At $n=200$, ER recall remains 0.998 while precision is 0.749, indicating that false positives account for much of the residual topology error.


A difference in true-edge weight error is also evident between the two configurations, as shown in Fig.~\ref{fig:synthetic_recovery}.
For ER networks, the mean $E_{\mathrm{edge}}$ is 0.136, while for Schultz networks it is 0.077.
At $n=200$, the true-edge errors are 0.146 and 0.049, respectively. These errors correspond to an idealized setting in which derivatives are exact, and observations are noise-free.

\subsection{SimBench Topology}

\begin{table}[t]
 \centering
 \caption{NetworkSINDy performance on SimBench cases with calibrated SG derivatives.
 F1, recall, specificity, and weight error average 600 evaluation
 trials per noise level (six cases, five perturbation amplitudes, and 20 evaluation seeds). Precision averages only trials with at least one predicted edge; their count is $n_P$. Edge detection uses
 $\tau=0.05$.}
 \label{tab:hv_noise}
 \setlength{\tabcolsep}{3pt}
 \begin{tabular}{rrrrrrr}
 \hline
 $\epsilon$ & Spec. & Recall & Prec. & $n_P$ & F1
 & $E_{\mathrm{edge}}$\\
 \hline
 0     & 0.998 & 0.941 & 0.934 & 600 & 0.936 & 0.072\\
 0.001 & 0.993 & 0.847 & 0.758 & 600 & 0.797 & 0.468\\
 0.005 & 0.987 & 0.575 & 0.518 & 582 & 0.473 & 0.806\\
 0.01  & 0.985 & 0.410 & 0.372 & 497 & 0.318 & 0.947\\
 0.05  & 0.994 & 0.091 & 0.240 & 298 & 0.097 & 0.998\\
 0.1   & 0.997 & 0.044 & 0.213 & 284 & 0.057 & 0.999\\
 \hline
 \end{tabular}
\end{table}


Observation noise reduces NetworkSINDy's topology recovery
across the six SimBench cases
(Table~\ref{tab:hv_noise}).
In the absence of observation noise, the mean specificity, recall, precision, and F1 are approximately 0.998, 0.941, 0.934, and 0.936. As noise increases, F1 drops to 0.797 at $\epsilon=0.001$, 0.473 at $\epsilon=0.005$, and 0.057 at $\epsilon=0.1$.

At the highest noise level, specificity remains 0.997, while recall and F1 are only 0.044 and 0.057. Since true non-edges are abundant, a comparatively high specificity can coexist with poor edge recovery. Thus, specificity needs to be interpreted alongside F1 and precision; in this sparse-network setting, relying on specificity alone would overstate performance.

Within the tested range, stronger initial frequency perturbations lead to improved topology recovery. Averaged across the six cases, the noise-free F1 increases from 0.792 at $\delta_\omega=0.01$ to 0.989 at $\delta_\omega=1$.
At $\epsilon=0.005$, the corresponding F1 values are 0.026 and 0.714, 
at $\epsilon=0.01$, F1 is below 0.001 $\delta_\omega=0.01$ and 0.533 at $\delta_\omega=1$. This trend is consistent with stronger perturbation producing more informative transients. However, even the largest tested perturbation yields only F1 = 0.200 at $\epsilon=0.1$, illustrating that increasing the perturbation amplitude cannot fully compensate for observation noise.


\begin{figure*}
   \centering
\includegraphics[width=0.95\textwidth]{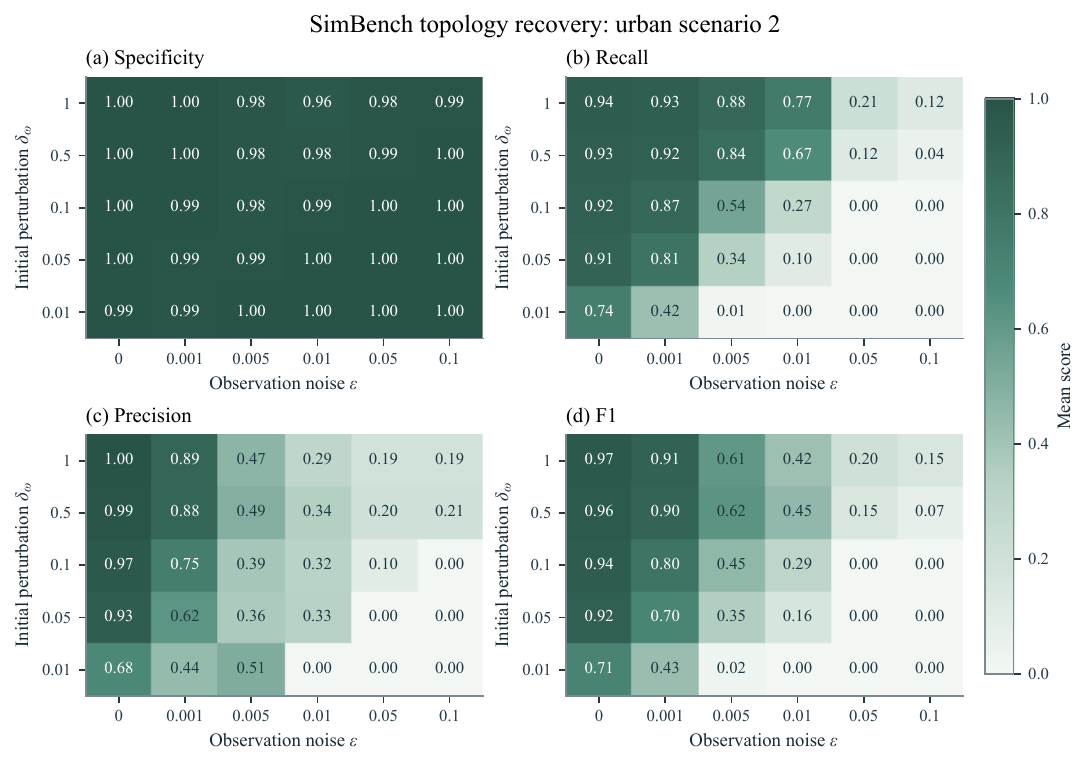}
\caption{\label{fig:hv_urban_topology} 
NetworkSINDy topology recovery on SimBench urban scenario 2 (U2, 120 nodes) with calibrated SG derivatives and $\tau=0.05$. 
Precision is defined only when an edge is predicted. Larger perturbations generally improve F1, while high specificity alone can coexist with poor edge recovery.
}
\end{figure*}

Figure~\ref{fig:hv_urban_topology} shows the largest case. Across all six cases (Table~\ref{tab:hv_case_summary}), noise-free F1 ranges from 0.899 to 0.957 and F1 at
$\epsilon=0.005$ ranges from 0.411 to 0.543.
This degradation appears in both network types and all three scenarios.

\begin{table}[t]
 \centering
 \caption{NetworkSINDy means for the six SimBench cases with calibrated SG derivatives and fixed threshold $\tau=0.05$. Parentheses in the F1 headings give the noise amplitude. Each F1 and $E_{\mathrm{edge}}$ entry averages five perturbation amplitudes and 20 evaluation seeds. }
 \label{tab:hv_case_summary}
 \begin{tabular}{lrrrrr}
\hline
Case & Nodes & Edges & F1 $(0)$ & F1 $(0.005)$
& $E_{\mathrm{edge}}(0)$ \\
\hline
M0 & 64  & 64  & 0.952 & 0.543 & 0.076\\
M1 & 94  & 94  & 0.938 & 0.503 & 0.086\\
M2 & 114 & 114 & 0.928 & 0.471 & 0.085\\
U0 & 82  & 90  & 0.957 & 0.468 & 0.037\\
U1 & 100 & 108 & 0.944 & 0.440 & 0.061\\
U2 & 120 & 128 & 0.899 & 0.411 & 0.085\\
  \hline
 \end{tabular}
\end{table}

\subsection{SimBench Weight Recovery and Statistical Diagnostics}

With calibrated SG derivatives, NetworkSINDy's mean true-edge
relative error is 0.072 without observation noise. It increases to 0.468 at $\epsilon=0.001$, 0.806 at $\epsilon=0.005$, and 0.999 at $\epsilon=0.1$ (Table~\ref{tab:hv_noise}). 

\begin{samepage}
After within-condition Holm correction~\cite{holm1979simple}
at $\alpha=0.1$, two-sided Wilcoxon signed-rank
tests~\cite{wilcoxon1992individual} reject the zero-centered signed-error null in 93.1\% of true-edge--condition tests. These tests assess error centering, while $E_{\mathrm{edge}}$ measures error magnitude.
\par
\end{samepage}
\begin{figure*}[t]
 \centering
 \includegraphics[width=0.95\textwidth]{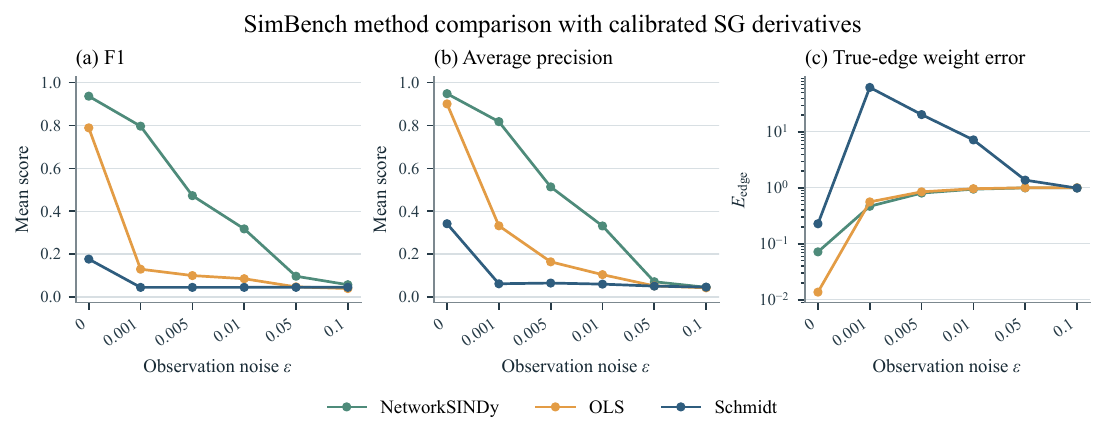}
 \caption{SimBench method comparison with shared SG differentiation, averaged over cases and perturbation amplitudes. NetworkSINDy
 has the highest mean F1, while OLS has the smallest noise-free
 weight error. Weight errors use a logarithmic scale.}
 \label{fig:comparison_simbench}
\end{figure*}


\begin{figure*}[t]
 \centering
 \includegraphics[width=0.95\textwidth]{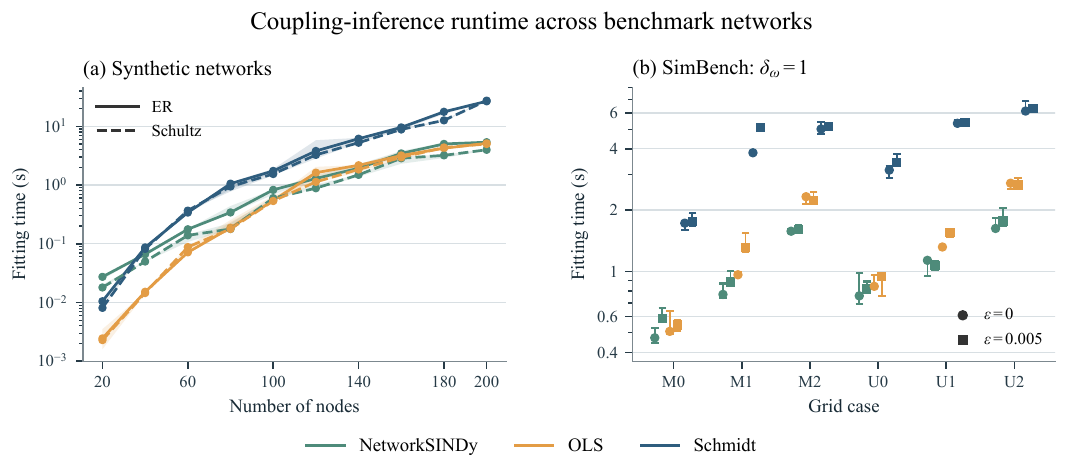}
 \caption{Coupling-inference times on synthetic (a) and
 SimBench (b, $\delta_\omega=1$) networks. In (a), solid and dashed lines represent ER and Schultz networks, respectively.
In (b), circles and squares represent $\epsilon=0$ and $\epsilon=0.005$, respectively.
Colors distinguish the reconstruction methods. Points show median times over three repetitions.
Shaded bands in (a) and error bars in (b) show the minimum--maximum range of these repetitions.
M0--M2 and U0--U2 denote mixed and urban scenarios.}
 \label{fig:comparison_runtime}
\end{figure*}

\subsection{Comparison with OLS and Schmidt Reconstruction}

\subsubsection{Synthetic networks}
On the noise-free synthetic networks with exact model derivatives, OLS gives lower mean true-edge weight errors than NetworkSINDy (Table~\ref{tab:synthetic_summary}).
Its mean $E_{\mathrm{edge}}$ is negligible for ER and 0.023 for Schultz, compared with 0.136 and 0.077 for NetworkSINDy.
At the fixed threshold, OLS achieves F1 $=1$ on ER, while NetworkSINDy achieves higher F1 on Schultz (0.931 versus 0.588).

Schmidt's method achieves a mean AP of $0.980$ on the ER network and a shared-Otsu F1 of $0.973$ on ER networks, whereas its mean fixed-threshold F1 is only $0.156$. The effective edge ranking it produces on this network illustrates why thresholded detection and coefficient ranking must be assessed independently. On Schultz networks, its AP is $0.846$, and its Otsu F1 is $0.676$. 

In the noise experiment at $n=100$, NetworkSINDy has the highest mean F1 and the lowest mean $E_{\mathrm{edge}}$ at every tested $\epsilon>0$ in both configurations.
Its mean F1 is 0.686 (ER) and 0.911 (Schultz) at $\epsilon=0.005$, and 0.277 and 0.359, respectively, at $\epsilon=0.1$.
Under nonzero noise, OLS and Schmidt predict nearly all node pairs as edges at $\tau=0.001$.

\subsubsection{SimBench networks}

With common calibrated SG derivatives, NetworkSINDy has the highest mean F1 at every tested noise amplitude
(Fig.~\ref{fig:comparison_simbench}). 
Without observation noise,
F1 is 0.936 for NetworkSINDy, 0.789 for OLS, and 0.177 for Schmidt.
The corresponding AP scores are 0.948, 0.901, and 0.342.
OLS has the smallest noise-free weight error: 0.014, compared with 0.072 for NetworkSINDy and 0.228 for Schmidt.

At $\epsilon=0.001$, NetworkSINDy retains F1 of 0.797, compared with 0.130 for OLS and 0.045 for Schmidt. At the highest noise level, all methods have low F1 and AP, and Schmidt's AP slightly exceeds NetworkSINDy's. 
One Schmidt fit at $\epsilon=0.1$ failed because the singular value decomposition did not converge.



\subsubsection{Runtime Comparison}
\label{subsec:runtime_results}

Timing experiments were performed using an Intel Core i7-1360P processor with a base clock frequency of 2.20~GHz.
Figure~\ref{fig:comparison_runtime} compares coupling-inference times. Each timing input is fitted in three serial repetitions,
and we report the median time. NetworkSINDy
is faster than OLS in 11 of 12 SimBench timing cases, with median times of 0.472--1.770 seconds per fit. Among these 11 conditions, its median-time ratio to OLS ranges from 0.599 to 0.930, corresponding to approximately 7--40\% shorter fitting times. In the remaining condition, NetworkSINDy takes 7.4\% longer than OLS. Schmidt's median times range from 1.726 to 6.336 seconds, exceeding NetworkSINDy's in all 12 conditions.

For synthetic networks, the relative computational cost depends on the specific benchmark configuration. With $n=200$, NetworkSINDy requires 5.378 seconds on an ER network, compared to 5.145 seconds for OLS; on a Schultz network, NetworkSINDy takes 3.994 seconds, while OLS requires 5.016 seconds. 
Schmidt requires 26.803 and 27.454 seconds, respectively.
These results show that NetworkSINDy remains computationally competitive with OLS and requires substantially less time than Schmidt on larger synthetic networks. Its speed advantage over OLS is more consistent across the tested SimBench conditions.


\section{CONCLUSIONS AND OUTLOOK}\label{sec:discussion}
The proposed NetworkSINDy framework successfully recovers sparse interaction structures and coupling strengths
from simulated power grid transients while preserving the physical meaning of each potential coupling relationship.

Its node-local formulation integrates known interaction laws, non-negative sparse regression, and post-fit symmetrization.
The inferred coefficients retain their physical significance as effective coupling strengths, providing an interpretable representation of the reconstructed network.


A simulation using the learned coupling matrix can reproduce the key features of frequency transients from an initial state excluded from fitting. Using both synthetic data and the SimBench dataset, this study evaluates the reconstruction of network topology and coupling weights across varying network topologies, disturbance magnitudes, and observation noise levels, providing a reproducible benchmark for comparing reconstruction methods.

Across the six SimBench cases, the results show that the method detects edges reliably at low noise but performs less effectively regarding the accuracy of coupling weight estimation. 
Weak perturbations and noisy observations lower precision, recall, and F1, whereas non-edge specificity remains high because true edges are sparse: non-existent edges dominate the set of candidate edge pairs.


Future work will proceed along several directions. First, we will vary network topology and coupling-weight heterogeneity independently to assess their individual effects on reconstruction accuracy.
Second, the framework should be extended to unknown node parameters and real-world power grid data, while addressing practical challenges such as noise, missing data, and asynchronous sampling. Third, incorporating probabilistic approaches (e.g., particle filters, Bayesian sparse regression) could quantify uncertainty in the recovered topology and provide confidence bounds on the identified couplings.


\begin{acknowledgements}
We sincerely acknowledge the funding from the Helmholtz Association and the Networking Fund through Helmholtz AI and under grant no. VH-NG-1727 as well as by the Deutsche Forschungsgemeinschaft (DFG, German Research Foundation) -- 556503410.
\end{acknowledgements}

\section*{Data Availability}
The code supporting this study is available on GitHub~\cite {wen_networksindy_code}.
SimBench grid models are publicly available~\cite{meinecke2020simbench}.

\bibliography{Reference_clean}

@misc{wen_networksindy_code,
  author = {Wen, Xinyi},
  title = {{NetworkSINDy}: Code and figure data},
  year = {2026},
  howpublished = {\href{https://github.com/XinyiWenv/NetworkSINDy-Inferring-the-topology-of-complex-power-networks}{GitHub repository}}
}

@techreport{lombardi2021timing,
  author      = {Lombardi, Michael A.},
  title       = {An Evaluation of Dependencies of Critical
                 Infrastructure Timing Systems on the
                 Global Positioning System ({GPS})},
  institution = {National Institute of Standards and Technology},
  type        = {NIST Technical Note},
  number      = {2189},
  year        = {2021},
  doi         = {10.6028/NIST.TN.2189}
}

@article{gao2022autonomous,
  title={Autonomous inference of complex network dynamics from incomplete and noisy data},
  author={Gao, Ting-Ting and Yan, Gang},
  journal={Nature Computational Science},
  volume={2},
  number={3},
  pages={160--168},
  year={2022},
  publisher={Nature Publishing Group US, New York}
}

@article{delabays2025hypergraph,
  title={Hypergraph reconstruction from dynamics},
  author={Delabays, Robin and De Pasquale, Giulia and D{\"o}rfler, Florian and Zhang, Yuanzhao},
  journal={Nature Communications},
  volume={16},
  number={1},
  pages={2691},
  year={2025},
  publisher={Nature Publishing Group UK, London}
}

@article{schultz2014random,
  title={A random growth model for power grids and other spatially embedded infrastructure networks},
  author={Schultz, Paul and Heitzig, Jobst and Kurths, J{\"u}rgen},
  journal={The European Physical Journal Special Topics},
  volume={223},
  number={12},
  pages={2593--2610},
  year={2014},
  publisher={Springer}
}

@inproceedings{lokhov2018online,
  title={Online learning of power transmission dynamics},
  author={Lokhov, Andrey Y and Vuffray, Marc and Shemetov, Dmitry and Deka, Deepjyoti and Chertkov, Michael},
  booktitle={2018 Power Systems Computation Conference (PSCC)},
  pages={1--7},
  year={2018},
  organization={IEEE}
}

@article{meinecke2020simbench,
  title={Simbench—a benchmark dataset of electric power systems to compare innovative solutions based on power flow analysis},
  author={Meinecke, Steffen and Sarajli{\'c}, D{\v{z}}anan and Drauz, Simon Ruben and Klettke, Annika and Lauven, Lars-Peter and Rehtanz, Christian and Moser, Albert and Braun, Martin},
  journal={Energies},
  volume={13},
  number={12},
  pages={3290},
  year={2020},
  publisher={MDPI}
}

@article{thurner2018pandapower,
  title={pandapower—an open-source python tool for convenient modeling, analysis, and optimization of electric power systems},
  author={Thurner, Leon and Scheidler, Alexander and Sch{\"a}fer, Florian and Menke, Jan-Hendrik and Dollichon, Julian and Meier, Friederike and Meinecke, Steffen and Braun, Martin},
  journal={IEEE Transactions on Power Systems},
  volume={33},
  number={6},
  pages={6510--6521},
  year={2018},
  publisher={IEEE}
}

@incollection{wilcoxon1992individual,
  title={Individual comparisons by ranking methods},
  author={Wilcoxon, Frank},
  booktitle={Breakthroughs in statistics: Methodology and distribution},
  pages={196--202},
  year={1992},
  publisher={Springer}
}

@article{holm1979simple,
  title={A simple sequentially rejective multiple test procedure},
  author={Holm, Sture},
  journal={Scandinavian journal of statistics},
  pages={65--70},
  year={1979},
  publisher={JSTOR}
}

@article{otsu1979threshold,
  title={A threshold selection method from gray-level histograms},
  author={Otsu, Nobuyuki},
  journal={IEEE transactions on systems, man, and cybernetics},
  volume={9},
  number={1},
  pages={62--66},
  year={1979},
  publisher={IEEE}
}

@article{savitzky1964smoothing,
  title={Smoothing and differentiation of data by simplified least squares procedures.},
  author={Savitzky, Abraham and Golay, Marcel JE},
  journal={Analytical chemistry},
  volume={36},
  number={8},
  pages={1627--1639},
  year={1964},
  publisher={ACS Publications}
}

@article{zou2005regularization,
  title={Regularization and variable selection via the elastic net},
  author={Zou, Hui and Hastie, Trevor},
  journal={Journal of the Royal Statistical Society Series B: Statistical Methodology},
  volume={67},
  number={2},
  pages={301--320},
  year={2005},
  publisher={Oxford University Press}
}

@book{anderson2021power,
    title        = {Power system protection},
    author       = {Anderson, Paul M and Henville, Charles F and Rifaat, Rasheek and Johnson, Brian and Meliopoulos, Sakis},
    year         = 2021,
    publisher    = {John Wiley \& Sons},
    doi          = {10.1002/9781119513100}
}

@article{basiri2018inferring,
    title        = {Inferring power-grid topology in the face of uncertainties},
    author       = {Basiri, Farnaz and Casadiego, Jose and Timme, Marc and Witthaut, Dirk},
    year         = 2018,
    journal      = {Physical Review E},
    volume       = 98,
    number       = 1,
    pages        = {012305},
    doi          = {10.1103/PhysRevE.98.012305}
}

@inproceedings{bolognani2013identification,
    title        = {Identification of power distribution network topology via voltage correlation analysis},
    author       = {Bolognani, Saverio and Bof, Nicoletta and Michelotti, Davide and Muraro, Riccardo and Schenato, Luca},
    year         = 2013,
    booktitle    = {52nd IEEE Conference on Decision and Control},
    pages        = {1659--1664},
    doi          = {10.1109/CDC.2013.6760120},
    organization = {IEEE}
}

@article{brunton_discovering_2016,
    title        = {Discovering governing equations from data by sparse identification of nonlinear dynamical systems},
    author       = {Brunton, Steven L. and Proctor, Joshua L. and Kutz, J. Nathan},
    year         = 2016,
    journal      = {Proceedings of the National Academy of Sciences},
    volume       = 113,
    number       = 15,
    pages        = {3932--3937},
    doi          = {10.1073/pnas.1517384113},
    url          = {https://pnas.org/doi/full/10.1073/pnas.1517384113}
}

@article{deka2017structure,
    title        = {Structure learning in power distribution networks},
    author       = {Deka, Deepjyoti and Backhaus, Scott and Chertkov, Michael},
    year         = 2017,
    journal      = {IEEE Transactions on Control of Network Systems},
    publisher    = {IEEE},
    volume       = 5,
    number       = 3,
    pages        = {1061--1074},
    doi          = {10.1109/TCNS.2017.2673546}
}

@article{erd6s1959random,
    title        = {On random graphs},
    author       = {Erd\H{o}s, P. and R\'enyi, A},
    year         = 1959,
    journal      = {Publicationes Mathematicae Debrecen},
    volume       = 6,
    pages        = {290--297},
    doi          = {10.5486/PMD.1959.6.3-4.12}
}

@article{filatrella2008analysis,
    title        = {Analysis of a power grid using a Kuramoto-like model},
    author       = {Filatrella, Giovanni and Nielsen, Arne Hejde and Pedersen, Niels Falsig},
    year         = 2008,
    journal      = {The European Physical Journal B},
    publisher    = {Springer},
    volume       = 61,
    number       = 4,
    pages        = {485--491},
    doi          = {10.1140/epjb/e2008-00098-8}
}

@article{gilbert1959random,
    title        = {Random graphs},
    author       = {Gilbert, Edgar N},
    year         = 1959,
    journal      = {The Annals of Mathematical Statistics},
    publisher    = {JSTOR},
    volume       = 30,
    number       = 4,
    pages        = {1141--1144},
    doi          = {10.1214/aoms/1177706098}
}

@book{golub2013matrix,
    title        = {Matrix computations},
    author       = {Golub, Gene H and Van Loan, Charles F},
    year         = 2013,
    publisher    = {JHU press},
    doi          = {10.56021/9781421407944}
}

@inproceedings{hamid2022power,
    title        = {Power grid parameter estimation using sparse identification of nonlinear dynamics},
    author       = {Hamid, Asif and Rafiq, Danish and Nahvi, Shahkar Ahmad and Bazaz, Mohammad Abid},
    year         = 2022,
    booktitle    = {2022 International Conference on Intelligent Controller and Computing for Smart Power (ICICCSP)},
    pages        = {1--6},
    doi          = {10.1109/ICICCSP53532.2022.9862464},
    organization = {IEEE}
}

@article{huang2019reweighted,
    title        = {Reweighted compressed sensing-based smart grids topology reconstruction with application to identification of power line outage},
    author       = {Huang, Keke and Xiang, Zili and Deng, Wenfeng and Tan, Xiaoqi and Yang, Chunhua},
    year         = 2019,
    journal      = {IEEE Systems Journal},
    publisher    = {IEEE},
    volume       = 14,
    number       = 3,
    pages        = {4329--4339},
    doi          = {10.1109/JSYST.2019.2958869}
}

@book{kundur2022power,
    title        = {Power system stability and control},
    author       = {Kundur, Prabha S and Malik, Om P},
    year         = 2022,
    publisher    = {McGraw-Hill Education}
}

@article{liu2011controllability,
    title        = {Controllability of complex networks},
    author       = {Liu, Yang-Yu and Slotine, Jean-Jacques and Barab{\'a}si, Albert-L{\'a}szl{\'o}},
    year         = 2011,
    journal      = {Nature},
    publisher    = {Nature Publishing Group UK London},
    volume       = 473,
    number       = 7346,
    pages        = {167--173},
    doi          = {10.1038/nature10011}
}

@article{liu2023partial,
    title        = {Partial correlation analysis based identification of distribution network topology},
    author       = {Liu, Yanli and Wang, Peng},
    year         = 2023,
    journal      = {CSEE Journal of Power and Energy Systems},
    publisher    = {CSEE},
    volume       = 9,
    number       = 4,
    pages        = {1493--1504}
}

@book{machowski2020power,
    title        = {Power System Dynamics: Stability and Control},
    author       = {Machowski, Jan and Lubosny, Zbigniew and Bialek, Janusz W and Bumby, James R},
    year         = 2020,
    publisher    = {John Wiley \& Sons}
}

@article{mangan_inferring_2016,
    title        = {Inferring Biological Networks by Sparse Identification of Nonlinear Dynamics},
    author       = {Mangan, Niall M. and Brunton, Steven L. and Proctor, Joshua L. and Kutz, J. Nathan},
    year         = 2016,
    journal      = {{IEEE} Transactions on Molecular, Biological and Multi-Scale Communications},
    volume       = 2,
    number       = 1,
    pages        = {52--63},
    doi          = {10.1109/TMBMC.2016.2633265},
    url          = {http://ieeexplore.ieee.org/document/7809160/}
}

@book{newman2018networks,
    title        = {Networks},
    author       = {Newman, Mark},
    year         = 2018,
    publisher    = {Oxford university press},
    doi          = {10.1093/oso/9780198805090.001.0001}
}

@article{saric2020symbolic,
    title        = {Symbolic regression for data-driven dynamic model refinement in power systems},
    author       = {Sari{\'c}, Andrija T and Sari{\'c}, Aleksandar A and Transtrum, Mark K and Stankovi{\'c}, Aleksandar M},
    year         = 2020,
    journal      = {IEEE Transactions on Power Systems},
    publisher    = {IEEE},
    volume       = 36,
    number       = 3,
    pages        = {2390--2402}
}

@article{schmidt2022inferring,
    title        = {Inferring Topology of Networks With Hidden Dynamic Variables},
    author       = {Schmidt, Raoul and Haehne, Hauke and Hillmann, Laura and Casadiego, Jose and Witthaut, Dirk and Sch{\"a}fer, Benjamin and Timme, Marc},
    year         = 2022,
    journal      = {IEEE access},
    publisher    = {IEEE},
    volume       = 10,
    pages        = {76682--76692},
    doi          = {10.1109/ACCESS.2022.3191665}
}

@article{speckhard2025grid,
    title        = {Grid Topology Estimation using an Information Theoretic Approach},
    author       = {Speckhard, Daniel T},
    year         = 2025,
    journal      = {arXiv e-prints},
    pages        = {arXiv--2505}
}

@article{strogatz2001exploring,
    title        = {Exploring complex networks},
    author       = {Strogatz, Steven H},
    year         = 2001,
    journal      = {Nature},
    publisher    = {Nature Publishing Group UK London},
    volume       = 410,
    number       = 6825,
    pages        = {268--276},
    doi          = {10.1038/35065725}
}

@article{timme2007revealing,
    title        = {Revealing network connectivity from response dynamics},
    author       = {Timme, Marc},
    year         = 2007,
    journal      = {Physical Review Letters},
    publisher    = {APS},
    volume       = 98,
    number       = 22,
    pages        = 224101,
    doi          = {10.1103/PhysRevLett.98.224101}
}

@article{weng2016distributed,
    title        = {Distributed energy resources topology identification via graphical modeling},
    author       = {Weng, Yang and Liao, Yizheng and Rajagopal, Ram},
    year         = 2016,
    journal      = {IEEE Transactions on Power Systems},
    publisher    = {IEEE},
    volume       = 32,
    number       = 4,
    pages        = {2682--2694},
    doi          = {10.1109/TPWRS.2016.2628876}
}

@article{witthaut_collective_2022,
    title        = {Collective nonlinear dynamics and self-organization in decentralized power grids},
    author       = {Witthaut, Dirk and Hellmann, Frank and Kurths, Jürgen and Kettemann, Stefan and Meyer-Ortmanns, Hildegard and Timme, Marc},
    year         = 2022,
    journal      = {Reviews of Modern Physics},
    volume       = 94,
    number       = 1,
    pages        = {015005},
    doi          = {10.1103/RevModPhys.94.015005},
    url          = {https://link.aps.org/doi/10.1103/RevModPhys.94.015005}
}

@article{yuan2022inverse,
    title        = {Inverse power flow problem},
    author       = {Yuan, Ye and Low, Steven H and Ardakanian, Omid and Tomlin, Claire J},
    year         = 2022,
    journal      = {IEEE Transactions on Control of Network Systems},
    publisher    = {IEEE},
    volume       = 10,
    number       = 1,
    pages        = {261--273},
    doi          = {10.1109/TCNS.2022.3199084}
}

\end{document}